\documentclass[prl,aps,english,reprint,superscriptaddress]{revtex4-2}
\usepackage[T1]{fontenc}
\usepackage[utf8]{inputenc}
\usepackage{bm}
\usepackage{amsmath}
\usepackage{amssymb}
\usepackage{bbold}
\usepackage{braket}
\usepackage{graphicx}
\usepackage{xcolor}

\definecolor{goodred}{rgb}{0.7,0,0}
\usepackage[colorlinks,urlcolor=blue,citecolor=blue,linkcolor=goodred]{hyperref}

\newcommand{\dd}[1]{\mathrm{d}#1\,}

\renewcommand{\Re}{\mathop{\mathrm{Re}}}
\renewcommand{\Im}{\mathop{\mathrm{Im}}}

\DeclareMathOperator{\tr}{tr}

\newcommand{\sgn}{\mathop{\mathrm{sgn}}}

\renewcommand{\vec}[1]{\bm{#1}}

\newcommand{\nuc}{N_{\rm uc}}

\graphicspath{{./figs/}}

\definecolor{PV-color}{rgb}{0.97,0.57,0.11}

\definecolor{KK-color}{rgb}{0.57,0.01,0.97}

\begin{document}

\title{Subgap optical absorption via collective modes in flat-band superconductors}

\author{P. Virtanen}
\email{pauli.t.virtanen@jyu.fi}
\affiliation{Department of Physics and Nanoscience Center, University of Jyv\"askyl\"a, P.O. Box 35 (YFL), FI-40014 University of Jyv\"askyl\"a, Finland}

\author{K. Kol{\'a}\v{r}}
\affiliation{Department of Applied Physics, Aalto University School of Science, FI-00076 Aalto, Finland}

\author{P. T\"orm\"a}
\affiliation{Department of Applied Physics, Aalto University School of Science, FI-00076 Aalto, Finland}

\author{T. T. Heikkil\"a}
\affiliation{Department of Physics and Nanoscience Center, University of Jyv\"askyl\"a, P.O. Box 35 (YFL), FI-40014 University of Jyv\"askyl\"a, Finland}

\begin{abstract}
We show how and when disorder or suitable orbital positions provide dipolar coupling of an electromagnetic field to the collective Leggett modes of a flat-band superconductor and determine its optical response. This provides a major deviation from the conventional Mattis-Bardeen response of superconductors due to the presence of in-gap absorption by collective modes.  
We reveal a direct connection of these results to the flat-band quantum metric,
finding that the collective mode spectral weight is proportional
to the difference between the physical and minimal quantum metric.
  We discuss the implications of these results on spectroscopy of twisted bilayer graphene.
  
\end{abstract}

\maketitle

\paragraph{Introduction.}

\def\projfb{\hat P}
\def\projrem{\hat Q}
\def\hc{h.c.}

Flat-band superconductivity requires multiorbital physics to produce 
superfluid weight, which arises from the quantum geometry of the Bloch functions~\cite{peotta2015-stn,toermae2022-ssq}.
Physically, orbitals are localized in specific spatial regions inside the unit cell,
and this configuration is visible in the quantum metric $g$. \cite{simon2020-clg,lim2015-gbs}
However, the superfluid weight $D_s$ is proportional to the \emph{minimal quantum metric} $g_{\rm min}$~\cite{huhtinen2022-rfb,tam2024-gis},
which corresponds to certain orbital positions which may differ from the physical ones.
This raises a question: do the physical orbital positions and quantum metric $g$ play some role in the superfluid response?

\begin{figure}[t!]
  \includegraphics{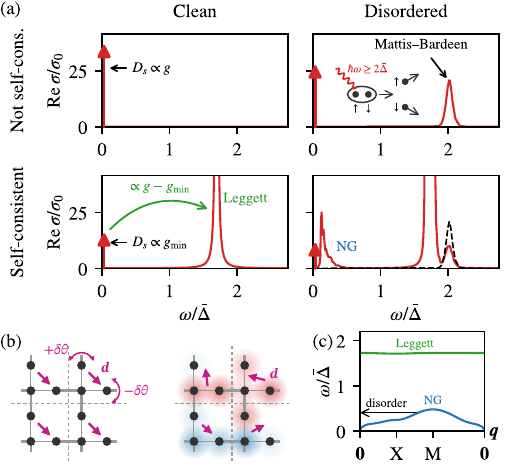}
  \caption{
    \label{fig:setup}
    (a) Optical absorption of a flat-band superconductor at frequencies below the band gap $E_g$, with (self-consistent) and without collective modes (non-self-consistent).
    The non-self-consistent clean superconductor response contains only superfluid weight $D_s$ given by the physical quantum metric $g$.
    In the disordered case at $T=0$, Cooper pair breaking at $\omega\ge2\Delta$ appears (Mattis-Bardeen response).
    In the self-consistent response, optically active intra-unit cell phase oscillation (Leggett) modes
    with dipole $\vec{d}$ (b) reduce $D_s$
    to its minimal quantum metric value $g_{\rm min}$, but are also visible in $\omega>0$ absorption.
    With disorder, also the Nambu-Goldstone (NG) collective mode (c) gains random dipole moments
    (b, right) couples to uniform (wavevector $\vec{q}=0$) EM field.
    Parameters:~\cite{fig1parameters}.
  }
\end{figure}

In this Letter, we find that the difference between the physical and minimal quantum metric
leads to finite-frequency absorption by intra-unit-cell oscillations of the order
parameter phase $\theta$ (see Fig.~\ref{fig:setup}), the Leggett/Bardasis--Schrieffer modes \cite{leggett1966-npf,bardasis1961-eps,blumberg2007-olc,klein2010-trs,lin2014-gsc,cea2016-slm,iskin2020-ceb,ahn2021-tor,niederhoff2025-ceo,giorgianni2019-lmc,shimano2020-hms}.
Concretely, the reduction of the non-self-consistent superfluid weight (related to $g$) to the self-consistent one (proportional to $g_{\rm min}$) \cite{tam2024-gis}
is due to coupling to collective modes. Only modes that are optically active
and have a dipole moment $\vec{d}\ne0$ can contribute to it. Consequently, their total optical spectral weight is proportional 
to the difference between the metric and the minimal one, $g-g_{\rm min}$. 

In the presence of disorder, we also find that the collective modes become generally optically active,
and subsume part of the pair-breaking Mattis--Bardeen \cite{mattis1958-toa} peak at $\omega\ge2\Delta$.
Also the nonzero-momentum $\vec{q}\ne0$ mode branches couple to the uniform electromagnetic (EM) field.
The optical absorption of disordered flat-band 2D superconductors is no longer gapped, resembling that of strongly
disordered superconductors \cite{cea2014-oep,pracht2017-oss,seibold2017-amb,khvalyuk2026-ddb} also at weak disorder strength.
Together with the suppression of kinetic energy and reduced dispersion of collective modes in flat bands, 
\cite{herzog-arbeitman2026-mbs,tovmasyan2016-ete,iskin2020-ceb,kalkan2026-qgc,xiao2025-eqg} these features cause
the low-frequency electromagnetic response to be dominated by collective modes.

\paragraph{Model.}
First, we show how a flat-band superconductor self-consistently responds to an external electric field $\vec{E}(t)$. 
We adopt the Bogoliubov--de Gennes (BdG) mean-field tight-binding description of a 
time-reversal and spin-rotation-symmetric flat-band superconductor,
with a lattice of unit cells $i=1,\ldots,N_{\rm uc}$, sublattices (orbitals) $s=1,\ldots,N_{\rm orb}$,
and electron annihilation operators $c_{x\uparrow/\downarrow}$, where we write $x=(i,s)$.

The superconducting mean field responds to the perturbation by the field, 
and we separate it $\Delta_{x}=|\bar{\Delta}_{x} + \eta_{x}|e^{i\theta_{x}}$
to independent amplitude $\eta_{x}$ and phase $\theta_{x}$ deviations from the unperturbed real $\bar{\Delta}$.
The on-site electric potential $\phi_{x}$ is another independent field.
The equation of motion \cite{seibold2021-thg} of the electron density matrix $\rho_{xa,x'b}(t)=\langle \Psi_{x'b}^\dagger(t) \Psi_{xa}(t) \rangle$,
$\Psi_{x1} = c_{x\uparrow}$, $\Psi_{x2} = c_{x\downarrow}^\dagger$ is
$\dot{\rho}(t) = -i[\mathcal{H}(t), \rho(t)]$, where
\begin{align}
  \mathcal{H}(t)=
  \tau_z[H_0+\phi(t)] + \tau_x  [\bar{\Delta}+\eta(t)] + \vec{J}\cdot\vec{A}(t) - \tau_y \bar{\Delta} \theta(t),
  \label{eq:HBdG}
\end{align}
where $\tau_{0,x,y,z}$ are the Pauli matrices in BdG space. The dynamics is driven by the external
vector potential $\vec{A} = -\int^t_0\dd{t}\vec{E}$, which couples via the current operator
$\vec{J}= [i\hat{\vec{x}},H_0]$ where $\hat{\vec{x}} \ket{x} = \vec{x}\ket{x}$,
and $\vec{x}=\vec{r}_{is}$ are the orbital positions in the lattice.
We assume the single-particle Hamiltonian $H_0$ has a flat band at zero energy, separated
by a large gap $E_g$ from other bands. We also define the flat band projector $\projfb$ and remote band projector $\projrem = 1 - \projfb $.
We also now restrict to the uniform pairing condition where all orbitals have the same equilibrium superconducting gap~\cite{tovmasyan2016-ete} with the local attractive interaction,
with $\hat{P}$ supported on $N_f\le{}N_{\rm orb}$ of the orbitals.

The collective fields are determined by self-consistency
conditions.  Here, we assume a local instantaneous
attractive interaction $U<0$, so that $\Delta_{is}(t)=U\langle
c_{x\downarrow}(t) c_{x\uparrow}(t)\rangle=U\bra{x1}\rho(t)\ket{x2}$.
The electric potential is determined from the Poisson equation, as the sum of a local Hartree and nonlocal Coulomb
contributions: $\phi_{x}(t) = U n_{x}(t) + \sum_{x'\ne{}x} V_{xx'} n_{x'}(t) + \phi_0$
where $n_{x'}(t) = \langle{}c_{x'\uparrow}^\dagger(t)c_{x'\uparrow}(t)\rangle=\bra{x'1}\rho(t)\ket{x'1}$,
and $\phi_0$ is a uniform potential that sets the equilibrium charge density.

Solving the above problem in linear response gives the collective mode
spectrum and the EM coupling. Writing $\mathcal{H}(t) = \mathcal{H}_0
+ \delta\mathcal{H}(t)$ and solving the time Fourier transformed equation
of motion gives the change $\delta \rho_\omega$ in the density matrix,
\begin{align}
  \label{eq:drho}
  \delta\rho_\omega
  =
  \sum_{\alpha\alpha'}
  \frac{
    f(E_\alpha) - f(E_{\alpha'})
  }{
    E_{\alpha} - E_{\alpha'} - \omega
  }
  \ket{\alpha}\bra{\alpha}\delta\mathcal{H}_\omega\ket{\alpha'}\bra{\alpha'},
\end{align}
where $\mathcal{H}_0\ket{\alpha}=E_{\alpha}\ket{\alpha}$ are the
equilibrium BdG solutions, and $f(E)=1/(e^{E/T} + 1)$ is the Fermi
function. Working at zero temperature and with a half-filled flat band,
we replace in what follows $f(E)\to \Theta(-E)$.

Consider now the solution for a clean flat band.
Inserting the frequency-dependent terms in the Hamiltonian into Eq.~\eqref{eq:drho}, we obtain that
$\delta\rho_\omega =\delta\rho^{\theta}_\omega +
\delta\rho^{\eta}_\omega+ 
\delta\rho^{\phi}_\omega+ 
\delta\rho^{A}_\omega$.
The first and last terms are the most relevant for the EM response, and their component in the flat-band subspace reads:
\begin{multline}
  \label{eq:theta-rho}
    \delta\rho^{\theta}_\omega \simeq \frac{2\bar{\Delta}^2 \tau_y + i\omega \bar{\Delta}\tau_z}{4\bar{\Delta}^2-\omega^2} \projfb \hat\theta\projfb \\
    +
    \frac{\bar{\Delta}}{2}
    \left[\tau_y \projrem\frac{1}{|H_0|} \hat \theta\projfb
      +i\tau_0 \projrem\frac{1}{H_0} \hat \theta\projfb \right] +\hc
\end{multline}
for the response to the order parameter phase
where we write $\hat \theta= \sum_{x} \ket{x}\bra{x} \theta_{x}$, and assume $\omega,\bar{\Delta} \ll E_g$.
Here, $|H_0|=\sum_{n}|\epsilon_n|P_n$ in terms of eigenvalues $\epsilon_n$ and projectors $P_n$ of $H_0$.
The response to the vector potential for a flat band is well-known to only consist of interband terms:
\begin{equation}
    \delta\rho^{A}_\omega \simeq \frac{\vec{A}}{2}\cdot \left[\tau_y  \projrem \hat {\vec{x}} \projfb+ i\tau_0  \projrem \frac{H_0}{|H_0|} \hat {\vec{x}} \projfb \right]  +\hc
\end{equation}
Note that this is frequency independent, and the same for superfluid weight ($\omega=0$)
and finite-frequency response.

\paragraph{Collective modes and dipoles.}

We now turn to solving the collective fields when a small $\vec{A}$ is applied.
The linearized self-consistency equations can be written as
\begin{align}
 &\left[
  \begin{pmatrix}
      1&0  \\
      0&v
  \end{pmatrix}
  -
  \frac{
    4\bar{\Delta}
    \hat{h}
  }{
    4\bar{\Delta}^2 - \omega^2
  }
  \begin{pmatrix}
    \bar{\Delta} & \frac{i\omega}{2}
    \\
    \frac{-i\omega}{2} & \bar{\Delta}
  \end{pmatrix}
  \right]
  \begin{pmatrix}
    \bar\Delta \theta \\
    \phi
  \end{pmatrix}
  =
  \begin{pmatrix}
    \frac{|U|}{2}
    \vec{j}\cdot\vec{A} \\ 0
  \end{pmatrix}
  \label{eq:fb-collective},
  \\
  &
  [\vec{j}]_{x}
  =
  \sum_{x'}[\projfb_{x'x} \projrem_{xx'} +\projrem_{x'x} \projfb_{xx'}] \vec{x}'
  \,,
  \;
  \hat{h}_{xx'} = N_f |P_{xx'}|^2
  \label{eq:fb-collective-u},
\end{align}
where  $v = (1 + U^{-1}V)^{-1}$.
The amplitude mode $\eta$ vanishes in linear response (see End Matter).
Self-consistency relation for the pair potential, $U^{-1} = -\bar{\Delta}^{-1}/(2N_f)$ was used above.

The coefficient matrix acting on the vector $(\bar{\Delta} \theta,\phi)^T$ in Eq.~\eqref{eq:fb-collective} 
reads $UL_{\omega}^{-1}$ in terms of the collective mode propagator $L_{\omega}$. 
The collective modes are its zero eigenvectors (poles of the propagator).
In a clean system, they can be labeled by momentum $\vec{q}$.
Neglecting Coulomb interaction [setting $V_{xx'}\mapsto 0$, $v \mapsto 1$ in Eq.~\eqref{eq:fb-collective}] gives the spectrum
\begin{align}
  \omega_{\vec{q}n}
  =
  2\bar{\Delta}[1 - \lambda_{\vec{q}n}],
\end{align}
where $0\le\lambda_{\vec{q}n}\le1$ are the eigenvalues of the orbital-geometric matrix
  $h^{ss'}_{\vec{q}}=\frac{N_f}{N_{\rm uc}} \sum_{\vec{k}} P_{\vec{k}+\vec{q}}^{ss'} P_{\vec{k}}^{s's}$,
the Fourier transform of $\hat{h}_{xx'}$ (the corresponding eigenvectors are $w_{\vec{q}n}$).
The spectrum is independent of orbital positions and coincides with
Ref.~\onlinecite{herzog-arbeitman2026-mbs}, where it was obtained
solving a many-body problem.  

In a clean system, only the uniform $\vec{q}=0$ modes couple to the electromagnetic field.
A finite EM-field-to-mode coupling requires a nonzero overlap of the mode vector $w$ with the right-hand side of
Eq.~\eqref{eq:fb-collective}, the \textit{dipole vector}:
\begin{align}
  \vec{u}_n
  &=
  \frac{\sqrt{N_f}}{2\nuc}(w_{\vec{0}n})^\dagger \vec{j}
  = \frac{\sqrt{N_f}}{\nuc}\sum_{x,x'} w_{\vec{0}n,x} (\vec{x}-\vec{x'})|\projfb_{xx'}|^2,
\label{eq:un-spatial}
\end{align}
Note that, crucially, this depends on orbital positions and that it can always be made nonzero by moving the orbitals with respect to each other.

\paragraph{Optical conductivity.}

The self-consistent $\delta\rho_\omega$ is used to obtain 
the low-frequency optical conductivity ${\rm Re}\sigma_{\mu\nu}(\omega)$ of the isolated flat band.
Since the current operator has no matrix elements inside the flat band \cite{huhtinen2023-cfb},
the geometric interaction contribution is important~\cite{carmichael2026-pqg}, and the conductivity becomes
\begin{align}
  \label{eq:chitotal0}
  \sigma_{\mu\nu} (\omega)
  = \frac{i}{\omega} \left( T_{\mathrm{dia}}+ \tr J_{\mu}\frac{\delta \rho_\omega}{\delta A_\nu}\right).
\end{align}
where $T_{\rm dia}$ is the diamagnetic part of the response.
Crucially, only $\delta \rho_\omega^{\theta}$ and $\delta \rho_\omega^{A_\nu}$ have a $\tau_0$ term and induce a current,
leading to the following decomposition
\begin{align}
  \label{eq:chitotalnew}
  \sigma_{\mu\nu} (\omega)
  &= \sigma^0_{\mu\nu} (\omega) + \frac{i}{\omega}\tr J_{\mu}\frac{\delta \rho^\theta_\omega}{\delta A_\nu}
  =
  \sigma^0_{\mu\nu}(\omega) + \frac{ij_\mu^\dagger \hat{L}^{\theta\theta}_{\omega} j_\nu}{2\omega},
\end{align}
where $\sigma^0(\omega)$ is the non-self-consistent optical conductivity, whose low-frequency part in a flat band consists of only the superfluid weight at $\omega =0$,
i.e., $\sigma^0(\omega) =\frac{i}{\omega} 4 \bar\Delta \bar{g}$, illustrated in the top left of Fig.~\ref{fig:setup}(a).
Here, $\bar{g}$ is the Brillouin-zone average of the quantum metric.

Evaluating the optical conductivity, Eq.~\eqref{eq:chitotalnew}, we obtain explicitly that
\begin{align} \label{eq:chitotal} \sigma_{\mu\nu}  &= \frac{iD_{s,\mu\nu}}{\omega}
  +i\sum_{n\ne0}
  d_{n,\mu} d_{n,\nu}
  \frac{ 2\omega_{\vec{0}n} \omega }{ \omega^2 - \omega_{\vec{0}n}^2
  }
  \\ \vec{d}_n &= \vec{u}_n
\sqrt{2\bar{\Delta}(2\bar{\Delta}-\omega_{\vec{0}n})/\omega_{\vec{0}n}^2} 
\label{dipoledef}
\end{align}
where the superfluid weight is $D_{s,\mu\nu}=4\bar{\Delta}\bar{g}_{\mu\nu}^{\rm min}$,
and $\vec{d}_n$ are oscillation dipole moments of the Leggett modes
\footnote{
   Note $\vec{d}$ is 1st order momentum derivative;
   a different object from the quantum metric dipole (3rd derivative).
}.
This shows that in addition to a nonzero dipole vector $\vec{u}_n$, collective mode absorption 
further requires that the mode lies below the pair-breaking threshold $\omega_{\vec{0}n}<  2\bar{\Delta}$.

These results together lead us to a central observation of our work: the connection between the minimality of the quantum metric and optical absorption.
 From Eq.~\eqref{eq:chitotalnew} (see End Matter for details), one
finds that the difference between the physical and minimal quantum metric relates to the optical weight of the Leggett modes as
\begin{align}
  \label{eq:dsumrule}
  &\pi[\bar{g}_{\mu\mu} -
  \bar{g}_{\mu\mu}^{\rm min}]\min_n(2\bar{\Delta}-\omega_{\vec{0}n})
  \le\int_{0^+}^{\Lambda}d\omega\Re\sigma_{\mu\mu}(\omega)
  \\\notag
  &\quad\le\pi[\bar{g}_{\mu\mu} -
  \bar{g}_{\mu\mu}^{\rm min}]\max_{n\neq 0}(2\bar{\Delta}-\omega_{\vec{0}n})
  \,,
\end{align}
for $\omega_{\vec{q}n},\bar{\Delta}\ll\Lambda\ll{}E_g$.
The Leggett modes can therefore be optically active only if the quantum metric is not minimal; this is intuitive, as the minimal quantum metric corresponds to orbital positions such that the Peierls phase cancels the self-consistent change of the order parameter phase~\cite{huhtinen2022-rfb}.
If their frequencies are below $2\bar{\Delta}$ they have to be optically active whenever $\bar{g}\ne\bar{g}_{\rm min}$.
The reason the superfluid weight change and Leggett mode absorption are related can be
traced to the decomposition of Eq.~\eqref{eq:chitotalnew}, 
which shows that they have the same origin in the collective-mode response $\delta\rho^\theta_\omega$.

We finally remark on the role of Coulomb interaction:
Leggett optical weight is independent of it as long as 
the mode frequencies stay below $\Lambda$. Furthermore, Coulomb interaction cannot modify the superfluid weight, and its 
effect on the Leggett modes is weak as they do not correspond to long-wavelength charge oscillations. The interplay between Coulomb interaction, collective modes, and quantum geometry is considered in~\cite{pontus2026}.
Note that Eq.~\eqref{eq:dsumrule} differs from the sum rule of Ref.~\cite{verma2021-osw}
as it describes the orbital position dependence, and also from those of insulators
\cite{souza2000-pli,resta2011-ism}, which relate the $\omega^{-1}$
moment of conductivity to geometric quantities.

\paragraph{Examples.}

\begin{figure}
  \includegraphics{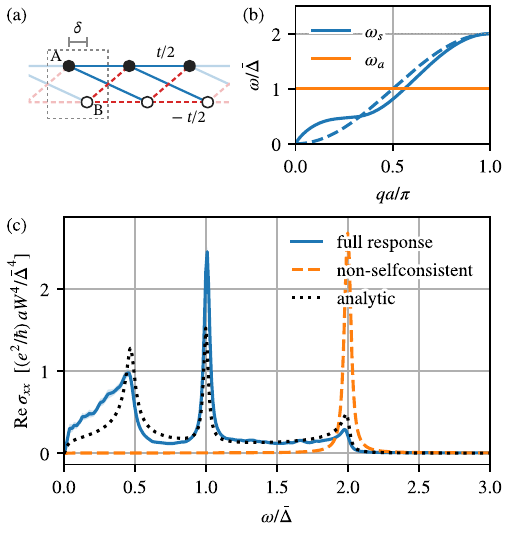}
  \caption{
    \label{fig:chidis}
    Optical conductivity in the presence of potential disorder, showing total and non-self-consistent parts.
    When orbitals are in minimal positions, absorption vanishes without disorder.
    Disorder couples both Leggett and NG modes to the EM field.
    Here we use the Coulomb interaction $V_{isjs'}^{-1}=\epsilon_0|\vec{r}_{is}-\vec{r}_{js'}|$, where $\epsilon_0$ is the vacuum permittivity, assuming $V_{isis'}=0$,
    disorder amplitude $W=0.2\bar{\Delta}$, broadening $\Im\omega=0.02\bar{\Delta}$.
    (a)
    Illustration of Creutz ladder, with hopping $t/2$ (solid) and $-t/2$ (dashed)
    and orbital positions offset by $\delta$. The grey dashed line indicates the unit cell.
    (b)
    Collective mode dispersion
    with NG ($\omega_s$) and Leggett ($\omega_a$) shown.
    Dashed lines: without Coulomb interaction.
    (c)
    Creutz ladder.
    Analytic result (dotted) shows Eq.~\eqref{eq:chixxan}. Static Hartree+Coulomb
    screening of potential disorder is included via effective amplitudes
    $W_0=2.3W$ and $W_1=2W$. Parameters: $n=300$ cells, $t\gg\bar{\Delta}$ and $\epsilon_0=1/(a \bar{\Delta})$, half-filled flat band.
  }
\end{figure}

As an example, consider the Creutz ladder, a
two-orbital model with two exactly flat bands [see Fig.~\ref{fig:chidis}(a)].  In
addition to the Nambu-Goldstone (NG) mode, which corresponds to the two
sublattices oscillating in phase, it has a low-energy flat Leggett
mode at $\omega=\Delta$ [see Fig.~\ref{fig:chidis}(b)], corresponding to opposing oscillations of the
order parameters on the two sublattices.  Crucially, for orbital
positions as in Fig.~\ref{fig:chidis}(a)
the dipole moment of this mode is $\vec{d}_1\propto{}\vec{u}_1=(\delta/4, -a/4)$ 
and it couples to the field along the ladder only if $\delta\ne0$.

Another application is to the Lieb lattice with staggered hopping.
There, if all the orbitals in the unit cell are on top of each other, naively
one would expect zero dipole. However, the sum rule Eq.~\eqref{eq:dsumrule},
together with the fact that the quantum metric is not minimal at such positions,
implies finite Leggett mode absorption even in this case.
Namely, the moments in Fig.~\ref{fig:setup}(b) consist then only
of the inter-unit cell part of Eq.~\eqref{eq:un-spatial}.

Finally, consider a quantum-geometrically trivial band with $\bar{g}_{\rm min}=0$. In this case, the collective modes
merge with pair-breaking excitations, $\omega_n = 2 \bar{\Delta}$, $\forall n\neq0$, and
thus even for nonzero dipole vectors, they have no absorption due to Eq.~\eqref{dipoledef}.
Such a scenario happens, for instance, in
the fully dimerized SSH chain. In this case, the $\bar{g}\to \bar{g}_{\rm min}$ weight transfer relates to the interband transitions only.

\paragraph{Selection rules.}

Crystal symmetries restrict which Leggett modes couple linearly to the EM field: the pattern of weights of the mode
on the sublattice sites must define a preferred direction, which can be associated with the polar vector $\vec{u}_n$.
A precise statement can be made as follows.
The eigenmodes $w_{\vec{0}n}$ can be labeled by irreps $\alpha$ of the symmetry group $G$ of the lattice,
whose elements $S_g$ act by permuting sublattice indices $s$. They transform the (real) vectors $w_{\vec{0}n}$ as
$S_gw_{\vec{0}n}=\sum_{m\in\alpha}w_{\vec{0}m}\alpha_{mn}(g)$ for $n\in\alpha$.
Symmetry of the projectors in Eq.~\eqref{eq:fb-collective-u} results to $S_g \mathcal{S}_g \vec{j}=\vec{j}$,
where $\mathcal{S}_g$ applies the operation on the vector, so that
\begin{eqnarray}
  \mathcal{S}_g
  \vec{u}_n
  = \frac{\sqrt{N_f}}{2N_{\rm uc}} w_{\vec{0}n}^\dagger S_g^\dagger S_g \mathcal{S}_g \vec{j}
  = \frac{\sqrt{N_f}}{2N_{\rm uc}} (S_g w_{\vec{0}n})^\dagger \vec{j} .
  \label{eq:symmetry}
\end{eqnarray}
This implies $\mathcal{S}_g\vec{u}_{n}=\sum_{m\in\alpha}\vec{u}_m\alpha_{mn}(g)$, i.e.,
nonzero $\vec{u}_n$ is allowed only if the irrep $\alpha$ of the mode is also an irrep of the vector representation $\mathcal{S}$,
and is in the translation-invariant directions.
Symmetry arguments for linear EM field coupling of Leggett modes were also considered in Refs.~\cite{kamatani2022-orl,nagashima2024-cli},
however, the condition here is stricter than the condition for a nonzero Lifshitz invariant.

Considering examples, in the Creutz ladder
without any orbital offset ($\delta=0$), for a mirror operation $M_y$ that swaps
the legs of the chain (and gauge $c_{js}\mapsto{}(-1)^jc_{js}$), the
antisymmetric mode $w_1=(1,-1)$ transforms under the 1-dimensional irrep $\alpha^{M_y}=-1$. The only way to make this consistent with Eq.~\eqref{eq:symmetry} is the vanishing  $x$-component of the dipole moment.  Setting a finite $|\delta|>0$ breaks $M_y$ and allows coupling to the field $A_x$.
Note that inversion symmetry forbids dipole moments only for inversion-even
Leggett modes: Inversion $\mathcal{I}$ around the
midpoint between A and B swaps $A\leftrightarrow{}B$ (and sign of
hopping on top/bottom rungs, absorbed into the gauge) so $\alpha_1^{\mathcal{I}}=-1$,
and $\alpha_1^{\mathcal{I}}\mathcal{S}\vec{u}_n=\vec{u}_n$ can be satisfied with nonzero $\vec{u}_n$.

\paragraph{Disorder.}

Disorder can generate dipole coupling for collective modes that do not
couple in the clean system.  Moreover, it enables Cooper pair breaking
and quasiparticle transitions, as the current operator matrix elements
within the flat band become nonzero. This latter feature is well
described within the Mattis--Bardeen picture \cite{mattis1958-toa} (see Fig.~\ref{fig:setup}):
Cooper pair breaking
dissipative transitions are possible at $\omega>2\Delta$; in addition thermal
quasiparticles at $T>0$ can generate dissipative response
$\propto{}e^{-\Delta/T}$. However, a
dipole moment is generated also for the NG collective mode, and
the dissipation associated with this dominates the subgap response.

Numerical results can be obtained directly using Eqs.~\eqref{eq:HBdG}
and \eqref{eq:drho}. We show an example in Fig.~\ref{fig:chidis}(c)
for the Creutz ladder at $T=0$: there are no thermal quasiparticles,
and the whole subgap dissipation is from coupling to the NG and Leggett
modes. The Mattis--Bardeen absorption peak disappears. Coulomb
interaction is included here (see End Matter).  Fig.~\ref{fig:setup}(a)
shows the result for the 2D Lieb lattice with broadly
similar results, except for the optically active Leggett mode, and
that Mattis-Bardeen peak is only partially reduced.

To gain analytic understanding, consider the case where
collective modes of the clean system have no dipole moment parallel to
the external field (say, in direction $\mu$), so that $j_{\mu}=0$
and $\sigma_{\mu\mu}=iD_{s,\mu\mu}/\omega$ at sub-gap frequencies. Perturbatively in the potential
disorder amplitude $W$, one finds that the lowest-order correction $j_{\mu,\vec{q}n}^{(1)}$ vanishes, so the disorder contribution
$\delta\sigma(\omega)=\langle\langle\sigma(\omega)-iD_s/\omega\rangle\rangle\propto[j_{\mu}^{(2)}]^2$
scales as $W^4$. 
The non-self-consistent absorption part is also of order $W^4$ (flat-band current operator $J\sim{}W$,
Mattis--Bardeen coherence factor $\sim{}W^2$),
in contrast to pure dispersive superconductors \cite{zimmermann1991-ocb} which have $\Re\sigma\propto{}W^2$.
Superfluid weight $D_s$ is also modified~\cite{kolar2026-swd}. 
The leading-order collective mode contribution can then be expressed in terms of the clean system collective modes $\omega_{\vec{q}n}$:
\begin{align}
  \label{eq:chixxan}
  \delta\sigma_{xx}(\omega)
  \simeq
  i\frac{1}{N_{\rm uc}}\sum_{\vec{q}n}\frac{2D_{\vec{q}n}\omega}{\omega^2 - \omega_{\vec{q}n}^2}
\end{align}
and an effective averaged dipole correlator $D_{\vec{q}n}$.
For the Creutz ladder, perturbation theory gives
(see End Matter) $D_{q0}=\frac{W^4}{2880\Delta^3}[15 + 5\cos(qa) +
  4\cos^2(qa)]$ for the NG mode coupling and $D_{q1} =
W^4/(576\Delta^3)$ for the Leggett mode. We plot this in
Fig.~\ref{fig:chidis} together with the numerical results;
difference from analytical results is due to Hartree interactions and Coulomb screening.
The suppression of the Mattis--Bardeen absorption peak at $\omega=2\bar{\Delta}$
is due to the collective phase/charge modes screening the pair currents.

\paragraph{Experimental implications.}

It is likely that the linear optical coupling of Leggett modes is allowed in twisted bilayer graphene (TBG).
The uniform-pairing effective model proposed in Ref.~\cite{herzog-arbeitman2026-mbs} with $D_3$ symmetry has Leggett modes with irrep $E$, which is in the in-plane vector representation \cite{bilbaoref}, and can have linear EM field coupling.
In the chiral limit, TBG can be modeled as a set of \textit{ideal} Chern flat bands, with ideal but non-uniform quantum geometry.
Because of the topological nature of the bands, their average quantum metric is lower bounded by $\tr\bar{g}\geq 1/(2\pi)$. \cite{ledwith2020-fci,xie2020-tbs}
Interestingly, in the case of the ideal Chern flat band, $\tr\bar{g} =\tr\bar{g}_{\rm min}= 1/(2\pi)$, but deviation
from this leaves room for Leggett couplings.

Note that the derivation in this paper assumes s-wave pairing, but we expect similar phenomenology to follow in unconventional pairing scenarios \cite{oh2021-eus,lake2022-pst}.
Other platforms with near-ideal bands are rhombohedral graphene and twisted bilayer TMDs, both of which have been shown to exhibit superconductivity. Although their precise pairing symmetry and origin are currently under debate, similar arguments should apply there, and thus we expect in-gap Leggett modes to 
be optically active and thus provide sub-gap resonant structures in the optical absorption.

\paragraph{Conclusions.}

We found a condition when Leggett modes are observable in the optical response of a flat-band superconductor and show how it connects to the difference between the physical and minimal quantum metric in superconductivity. While the superfluid weight is independent of the orbital positions and related to the minimal quantum metric, the visibility of the Leggett mode requires orbital positions that differ from the minimal quantum metric and allow an orbital-phase response. The connection of the minimality condition to the optical coupling may also indicate that other geometry-independent physical quantities than superfluid weight, which derive from quantum geometry, may correspond to a different minimality condition. For disordered systems, we showed that the Mattis-Bardeen peak diminishes and instead sub-gap Leggett mode and Nambu-Goldstone modes become visible. The characteristic flat-band collective modes predicted here can be studied in microwave experiments on superconducting moir\'e  \cite{tanaka2025-ssm} and other future flat-band materials. Our findings are relevant in light of the recent measurements \cite{tanaka2025-ssm,banerjee2025-sst} of the finite-frequency response of graphene-based superconductors assessing their superfluid weight via the kinetic inductance: we predict what to expect as those measurements are continued towards higher frequencies.

\paragraph{Acknowledgments}

\begin{acknowledgments}
We thank Sofia P\"ontys and Tim Kokkeler for useful discussions.
This work was supported by Jane and Aatos Erkko Foundation, Keele Foundation, Magnus Ehrnrooth Foundation,
and a collaboration between The Kavli Foundation, Klaus Tschira
Stiftung, and Kevin Wells, as part of the SuperC collaboration, and by a grant from the Simons Foundation
(SFI-MPS-NFS-00006741-12, P.T.) in the Simons Collaboration on New Frontiers in Superconductivity. This work was supported by the Research Council of Finland under project numbers 374169, 374165, 354735 and is part of the Finnish Centre of Excellence in Quantum Materials (QMAT).
P.V. acknowledges support by European Union’s HORIZON-RIA programme 331 (Grant Agreement No. 101135240 JOGATE).
\end{acknowledgments}

\paragraph{Data availability.}
Software used in this manuscript is publicly available. \cite{softwareref}

\paragraph{AI disclosure.}

Developing computer programs for the order $W^4$ perturbative calculation for $D_{\vec{q}n}$, numerical calculations, and plotting were carried out using AI assistance (Claude Opus 5.5). The authors have validated the programs produced, and cross-checked vs. manually written ones.

\bibliography{refs}

\appendix
\clearpage

\section*{End matter}

\let\oldparagraph\paragraph
\renewcommand{\paragraph}[1]{\oldparagraph{\bfseries #1}}

\paragraph{Response to external field.}

We have here defined the optical response function $\sigma$ as the
response to the external electric field.  Note that with Coulomb
screening included, they differ from the response functions to the
internal electric field \cite{cea2014-oep} as which optical
conductivity is often defined.

\paragraph{Amplitude mode.}

The amplitude part of $\delta\rho$ reads
\begin{multline}
  \label{eq:drho-eta}
  \delta\rho^{\eta}_\omega \simeq \frac{1}{2} \left[\tau_3 \projrem\frac{1}{H_0} \hat \eta\projfb 
    - \tau_1 \projrem\frac{1}{|H_0|} \hat \eta\projfb \right] +\hc
  \,,
\end{multline}
This has no intra-flatband component linear in $\eta$, so it does not contribute to the
propagator $L$, and there is no $\tau_0$ component, so it does
not contribute to current. Similarly $\delta\rho_\omega^A$ did not contain $\tau_1$,
and does not couple to $\eta$.

These results are found by noting that under the assumptions made,
Eq.~\eqref{eq:drho} becomes
\begin{align}
  \delta\rho_\omega = \sum_{nn'}[\frac{1}{-E_n-E_{n'}-\omega}\hat{p}_ns_{n-}\delta\mathcal{H}_\omega\hat{p}_{n'}s_{n'+}
    \\
    \notag - \frac{1}{E_n+E_{n'}-\omega}\hat{p}_ns_{n+}\delta\mathcal{H}_\omega\hat{p}_{n'}s_{n'-}]
\end{align}
where the energies and BdG parts of the projector are $E_n=\bar{\Delta}$ and $s_{n\pm}=\frac{1}{2}(1 \pm \tau_1)$
for $n$ in the flat band, and $E_n\simeq|\epsilon_n|$ and $s_{n\pm}=\frac{1}{2}(1\pm\sgn(\epsilon_n)\tau_3)$
for states in the remote bands. We also have $\sum_{n\in\mathrm{FB}}\hat{p}_n=\hat{P}$, $\sum_{n\not\in\mathrm{FB}}\hat{p}_n=\hat{Q}$,
$\sum_{n\not\in\mathrm{FB}}\frac{1}{\epsilon_n}\hat{p}_n=H_0^{-1}\hat{Q}$, $\sum_{n\not\in\mathrm{FB}}\frac{1}{|\epsilon_n|}\hat{p}_n=|H_0|^{-1}\hat{Q}$.
E.g. inserting $\delta\mathcal{H}_\omega = \tau_1\hat{\eta}$ gives then Eq.~\eqref{eq:drho-eta}.

\paragraph{Superfluid weight.}

Equation~\eqref{eq:chitotal} yields the superfluid weight as
\begin{align}
  \label{eq:eigpert}
  D_{s,\mu\nu}/(2\bar{\Delta})
  &=
  -w_0^\dagger h^{(\mu,\nu)} w_0
  -
  2\sum_{n\ne0} \frac{w_n^\dagger h^{(\nu)}w_0 w_0^\dagger h^{(\mu)}w_n}{\lambda_0 - \lambda_n}
\end{align}
where $h^{(\mu)}=\partial_{q_{\mu}}h_{\vec{q}}\rvert_{\vec{q}=0}$,
$h^{(\mu,\nu)}=\partial_{q_{\mu}}\partial_{q_{\nu}}h_{\vec{q}}\rvert_{\vec{q}=0}$,
$U=-2N_f\bar{\Delta}$, and $h_{\vec{0}}w_n=\lambda_nw_n$.
We can write $\vec{u}_n=w_n^\dagger i\partial_{\vec{q}} h_{\vec{q}} w_0\rvert_{\vec{q}=0}$.
Note $h_{\vec{q}}$ is hermitian and $h_{-\vec{q}}=h_{\vec{q}}^T$, so $w_n$ are real and $w_0^\dagger h^{(\mu)}w_0=0$.
The right-hand side of Eq.~\eqref{eq:eigpert} is the Hermitian eigenvalue perturbation theory expression for
$-\partial_{\vec{q}_{\mu}}\partial_{\vec{q}_{\nu}}\lambda_{\vec{q},0}\rvert_{\vec{q}=0}$.
This was also noted in Refs.~\cite{huhtinen2022-rfb,tam2024-gis,kalkan2026-qgc}.

The eigenvalues of $h_{\vec{q}}$ are in $[0,1]$ and the collective modes (without Coulomb) are in $\omega\in[0,2\bar{\Delta}]$.
Namely, writing $P_{\vec{k}}=t_{\vec{k}}t_{\vec{k}}^\dagger$,
for vector $v$ with $||v||^2=1$, we have $v^\dagger h_{\vec{q}}v=\frac{N_f}{N_{\rm uc}}\sum_{\vec{k}}|t_{\vec{k}+\vec{q}}^\dagger{}Vt_{\vec{k}}|^2\ge0$ where $V=\mathrm{diag}(v)$.
Also, $|t_{\vec{k}+\vec{q}}^\dagger{}Vt_{\vec{k}}|^2\le|Vt_{\vec{k}}|^2=\sum_{s} |v_s|^2 |t_{\vec{k}}^s|^2$,
and $N_{\rm uc}^{-1}\sum_{\vec{k}}|t_{\vec{k}}^s|^2=\hat{P}_{xx}=N_f^{-1}$, so that $0\le{}v^\dagger h_{\vec{q}}v\le1$.

\paragraph{$f$-sum rule.}

From Eq.~\eqref{eq:chitotalnew},
$\Re\sigma_{\mu\mu}(\omega>0) = 2 \pi \bar{\Delta} \sum_{n\ne0}\frac{\lambda_n|u_{n,\mu}|^2}{1-\lambda_n} \delta(\omega-\omega_n)$.
The Leggett optical weight is then $W_L=\frac{2}{\pi}\int_0^\Lambda d\omega\,\Re\sigma_{\mu\mu}(\omega) = 4\bar{\Delta}\sum_{n\ne0}\lambda_n|u_{n,\mu}|^2/(1-\lambda_n)$, for $2\bar{\Delta},\omega_{\vec{q}n}\ll{}\Lambda\ll{}E_g$.
On the other hand, writing $\chi=-i\omega\sigma$,
$\chi^{(0)} - D_s = 4\bar{\Delta}\sum_{n\ne0}|u_{n,\mu}|^2/(1-\lambda_n)=4\bar{\Delta}[\bar{g} - \bar{g}_{\rm min}]$ where $\bar{g}$ and $\bar{g}_{\rm min}$ are Brillouin zone averages of the (minimal) quantum metric. Consequently $2(\bar{g}-\bar{g}_{\rm min})\min_{n}[2\bar{\Delta}-\omega_n] \le W_L \le 2(\bar{g} - \bar{g}_{\rm min})\max_{n}[2\bar{\Delta}-\omega_n]\le 4\bar{\Delta}(\bar{g} - \bar{g}_{\rm min})$ bounds the Leggett mode optical weight. For a single Leggett mode, $W_L=2(\bar{g} - \bar{g}_{\rm min})(2\bar{\Delta}-\omega_n)$.

The Leggett weight $W_L$ is independent of Coulomb interaction. Namely,
$\chi(\Lambda) - \chi(0) = \chi^{(0)} - \chi_{\rm high} - D_s = W_L$,
where
$\chi_{\rm high}=-\frac{1}{2}j^\dagger L_{\Lambda}^{\theta\theta}j\simeq\frac{|U|}{2}|j|^2\ge0$,
since $\vec{j}$ couples only to the phase mode, and $L^{\theta\theta}(\omega)\to{}U$.
The first equation is directly from Eqs.~\eqref{eq:chitotalnew},\eqref{eq:chitotal},
and the second is the sum rule statement that holds for any $\sigma^{\rm reg}(\omega)=\sum_r A_r/(\omega+i0^+-\omega_r)$ with $\omega_r\ll\Lambda$.
All of $\chi^{(0)}$, $\chi_{\rm high}$ and $D_s$ are independent of Coulomb interaction.

\paragraph{Hartree + Coulomb screening.}

Without Coulomb interaction, flat-band superconductors at $\omega=0$
have soft charge modes \cite{tovmasyan2016-ete}, as visible in Eq.~\eqref{eq:fb-collective}
from $L^{\phi\phi}_{\vec{q},\omega=0}\propto{}q^{-2}$ at small $q$.  This static
attractive Hubbard response amplifies, e.g., potential disorder,
increasing at long wavelengths $q\to0$ until a cutoff from system size or
$\bar{\Delta}$. Long-range Coulomb interaction regularizes it,
allowing a weak-disorder regime to exist.

In the calculations with on-site potential disorder $z_{is}$,
independent and identically distributed in $[-W, W]$, the result of the static screening can be
qualitatively understood as renormalization
$W\mapsto{}W_{\mathrm{eff}}$ of the amplitude.  The effective
amplitude corresponds to the r.m.s.~value of the screened disorder
$\tilde{z}=L^{\phi\phi}U^{-1}vz$.  For the Creutz ladder, eigenvectors of
$L^{\phi\phi}_{\vec{q},\omega=0}$ are $q$-independent, so this can be
separated to different effective $W$ for orbital-symmetric and
antisymmetric disorder.

In our lattice calculations, the finite-size cutoff of the Coulomb interaction is smoothed
by periodic distance measure $|\vec{\delta}|\mapsto\sqrt{\sum_\mu\frac{L^2}{\pi^2}\sin^2[\pi\delta_\mu/L]}$.

\paragraph{Pair breaking.}

The frequency of the Mattis--Bardeen peak in Fig.~\ref{fig:setup} is not strongly changed
by disorder. This occurs since in flat bands, the effect of potential disorder $v$
on quasiparticle state energies $E$ is weaker than on the local value $\Delta_x$ of the order parameter.
Namely, for a localized quasiparticle the self-consistency equation reads $\Delta_x\approx-\frac{U\Delta_x}{2N_fE}$,
which pins the state energy at $E \approx -U/(2N_f) = \bar{\Delta}$. However, since $E = \sqrt{\Delta_x^2 + v^2}$,
the local order parameter $\Delta_x \approx \sqrt{\bar{\Delta}^2 - v^2}$ is reduced.

\paragraph{Disorder perturbation theory.}

Consider now the effect of on-site potential disorder $H_{\rm
  dis}=\sum_{x\sigma}z_{x}c_{x\sigma}^\dagger c_{x\sigma}$ to the
uniform electric field response $\chi$. Assume orbitals are at the minimal positions,
such that in Eq.~\eqref{eq:chitotal}, $j_{\mu}^{(0)}=0$ in the clean system.
We can then expand perturbatively
\begin{align}
  j_{\mu}^a
  &=
  \sum_{x} j_{\mu;x}^{a3,(1)} z_{x}
  +
  \sum_{x,x'} j_{\mu;xx'}^{a3,(2)} z_{x} z_{x'}
  +
  \ldots
\end{align}
Generally, the expansion coefficients follow from the disorder expansion
of correlation functions, for example:
\begin{align}
  \Pi_x^{aA_x}
  =
  \frac{1}{2}T\sum_{\omega_n}
  \tr (\tau_a\otimes\ket{x}\bra{x}) \tilde{G}_{\omega_n+\Omega} (\tau_0\otimes{}J_\mu) \tilde{G}_{\omega_n}
\end{align}
where $\tilde{G}_\omega = G + GZG + GZGZG+\ldots$ and
$G_\omega(\vec{k}) \simeq [i\omega -
  \tau_1\Delta]^{-1}\otimes{}P(\vec{k})$ and
$Z=\sum_{x}z_{x}\tau_3\otimes\ket{x}\bra{x}$. Here, $P(\vec{k})$
is the flat-band projector, and we switched to the standard Matsubara
Green function $\Omega\mapsto-i\omega$ analytic continuation method,
for simpler perturbation expansions.  For an isolated flat band, using
$J_\mu = \partial_{k_\mu}H_0(\vec{k})$ one finds the matrix element
\begin{align}
  \label{eq:Jhigh}
  G_{\omega}J_\mu G_{\omega'}
  \simeq
  G_{\omega}(\tau_3\otimes P\partial_kP) + (\tau_3 \otimes \partial_k P P) G_{\omega'}
\end{align}
valid up to $\mathcal{O}(1/E_g)$.  Direct calculation up to first
order gives $\Pi^{aA_x(1)}_{x}=0$.  For amplitude disorder
$Z_1=\sum_{x}\eta_{x}\tau_1\otimes\ket{x}\bra{x}$ however the
linear prefactor $j_{\mu;x}^{a1,(1)}\ne0$. Consequently,
potential disorder generates $j_{x}^a$ via (i) terms $\propto
z_{x}z_{x'}$ and (ii) terms $\propto \eta_{x}$; this amplitude
disorder $\eta_{x}$ is generated from potential disorder and is of
same order $\eta_{x}=\mathcal{O}(z^2)$.  Mechanical expansion of
$\chi$ in $z_{x}$ and taking the disorder average at the end is clearly
possible but cumbersome to do by hand. We have used AI assistance to
set up the symbolic computation of the result for $D_{qn}$ for the Creutz model in the main text.
It omits the static Hartree + Coulomb screening
of the potential disorder, and matches tight-binding calculations
accurately if they are neglected.

\paragraph{Suppression of pair breaking.}

Let us now argue why the pair-breaking absorption peak at
$\omega=2\Delta$ is suppressed by the collective mode contribution in
flat-band superconductors.

Consider then the expression for $\chi=-i\omega\sigma$ and the self-consistency
equations of the local fields $\Phi_{x}$, with
$x=(i,s,a)$, using Eq.~\eqref{eq:drho} for the paramagnetic +
collective part of $\chi$:
\begin{align}
  \label{eq:chi-sc}
  \chi &= \sum_{\alpha\alpha'} F_{\alpha\alpha'} \delta\mathcal{H}_{\alpha\alpha'} J_{\alpha'\alpha}
  \\
  \label{eq:phix-sc}
  \Phi_{x} &= \frac{1}{2}\sum_{y\alpha\alpha'} K_{xy} F_{\alpha\alpha'} \delta\mathcal{H}_{\alpha\alpha'} C_{y;\alpha'\alpha}
  \\
  \delta H_{\alpha\alpha'}
  &=
  J_{\alpha\alpha'} + \sum_x C_{x,\alpha\alpha'} \Phi_x
\end{align}
where we denote matrix elements as
$C_{x,\alpha\alpha'}=\bra{\alpha}\tau_a\otimes\ket{is}\bra{is}\ket{\alpha'}$,
$F_{\alpha\alpha'}=(f_\alpha -
f_{\alpha'})/(E_\alpha-E_{\alpha'}-\omega)$ and $K_{xy}$ is the
interaction ($K_{xy}=\delta_{xy}U$ without the Coulomb interaction).

Consider the pair-breaking resonance at $T=0$:
$E_{\alpha}-E_{\alpha'}\approx{}\omega\approx2\bar{\Delta}$, $f_{\alpha}=0$,
$f_{\alpha'}=1$. $\alpha,\alpha'$ can be restricted to the
disordered flat-band states.  For uniform pairing where $E_\alpha=\sqrt{\xi_\alpha^2+\bar{\Delta}^2}$,
the quasiparticle state energies $E_\alpha$ are in a narrow band of width $\propto{}W^2/\bar{\Delta}$ around $\pm\bar{\Delta}$.
Also, the coherence factors in the matrix element
$\bra{\alpha}\tau_{0/1}\otimes{}A\ket{\alpha'}=\frac{\xi_{\alpha}\mp\xi_{\alpha'}}{2\bar{\Delta}}A_{\alpha\alpha'}=\mathcal{O}(W)$ whereas
they are $\mathcal{O}(1)$ for $\tau_{2/3}$. Then, since $F\sim{}W^{-2}$ for $W\to0$, Eq.~\eqref{eq:phix-sc} reduces to
\begin{align}
  0 \simeq C^* (J + C^T \Phi)
\end{align}
in shorthand notation considering $(\alpha,\alpha')$ as a single
vector index so $C_{x,\alpha\alpha'}$ becomes a non-square matrix and
is here limited to $x=(i,s,a=2/3)$ including only the phase/charge
modes and $E_{\alpha'}<0<E_\alpha$.
$C^*$ is complex conjugation. Consequently,
the leading $\omega=2\Delta$ contribution in Eq.~\eqref{eq:chi-sc} comes from the part
\begin{align}
  \delta \mathcal{H}_{\perp} = (1 - C^\#) J
\end{align}
where $C^\# = C^T (C^* C^T)^{-1} C^*$ is the orthogonal projector.
How much of the pair-breaking peak remains depends on how
much of $J_{\alpha\alpha'}$ lies outside the span of the
phase/charge modes.

Eliminating the remote band admixture due to the impurity potential
$V$ in $\mathcal{H}_0=\bar{\mathcal{H}}_0 + \Delta\tau_1 + V\tau_3$,
we can write $\ket{\alpha} \simeq \ket{\alpha,\mathrm{FB}} +
\ket{\alpha,\mathrm{r}}$, where
$\ket{\alpha,\mathrm{r}}=-Q(Q\bar{\mathcal{H}}_0Q)^{-1}Q(V+i\tau_2\Delta)P\ket{\alpha,\mathrm{FB}}$
and $P$ is the flat-band projector and $Q=1-P$.  The flat-band
component $\ket{\alpha,\mathrm{FB}}$ is an eigenstate of
$P\mathcal{H}_0P$.  Then,
$J_{\alpha\alpha'}\simeq\bra{\alpha,\mathrm{FB}}\tau_0\otimes[iPXP,PVP]+\tau_2\otimes(PXQ\Delta
P+P\Delta Q X
P)\ket{\alpha',\mathrm{FB}}=\bra{\alpha_N,\mathrm{FB-N}}\frac{i}{2\bar{\Delta}}[PVP,[PVP,PXP]]\ket{\alpha_N',\mathrm{FB-N}}$
with $X$ the position operator. The last equation applies for uniform
pairing, where coherence factors factor out,
$\ket{\alpha,\mathrm{FB}}=\begin{pmatrix}u_{\alpha_N}&v_{\alpha_N}\end{pmatrix}^T\otimes{}\ket{\alpha_N,\mathrm{FB-N}}$.
The overlap question between $J$ and $C$ then depends only on the
structure of the flat band and disorder realization.

\end{document}